\documentclass[twocolumn]{aastex702}

\usepackage{amssymb}
\usepackage{lipsum}
\usepackage{bm}
\usepackage{amsmath}
\usepackage{wasysym}
\usepackage{cancel}
\usepackage{xspace}
\usepackage{nicefrac}
\usepackage{cancel}

\newcommand{\dd}{\mathrm{d}}
\newcommand{\ii}{\mathrm{i}}

\newcommand{\bound}{\partial}

\newcommand{\batman}{\texttt{batman}\@\xspace}
\newcommand{\pytransit}{\texttt{PyTransit}\@\xspace}
\newcommand{\tap}{\texttt{TAP}\@\xspace}

\newcommand{\juliet}{\texttt{juliet}\@\xspace}
\newcommand{\exofast}{\texttt{exofast}\@\xspace}
\newcommand{\roadrunner}{\texttt{RoadRunner}\@\xspace}
\newcommand{\jktebop}{\texttt{JKTEBOP}\@\xspace}

\newcommand{\squishy}{\texttt{squishyplanet}\@\xspace}
\newcommand{\jojo}{\texttt{jojo}\@\xspace}
\newcommand{\eclipsoid}{\texttt{eclipsoid}\@\xspace}
\newcommand{\lantern}{\texttt{greenlantern}\@\xspace}
\newcommand{\ellc}{\texttt{ellc}\@\xspace}

\newcommand{\limbdarkfast}{\texttt{limbdarkfast}\@\xspace}
\newcommand{\limbdarkfastWWW}{\href{https://github.com/davidkipping/limbdarkfast}{this URL}}

\begin{document}

\title{Elementary, My Dear Transit:\\
Limb Darkened Transits of Oblate Planets as Elementary Functions}

\author[orcid=0000-0002-4365-7366,sname='Kipping']{David Kipping}
\affiliation{Columbia University, 550 W 120th Street, New York NY 10027}
\email[show]{dkipping@astro.columbia.edu}  

\begin{abstract}
The calculation of high-accuracy transit light curves of planets in front of limb darkened stars necessitates an integration over the occulted region of the stellar disk. Previous work has shown how Green's theorem can convert these integrals into 1D form, but these are typically still solved numerically or contain elliptic integrals. Accordingly, no known limb darkening law yields transits in terms of purely elementary functions, whilst also being sufficiently accurate to describe real stars. Here, we show that the even-powers of a polynomial limb darkening law yield a purely elementary solution, even for oblate exoplanets. However, we argue this even-law is a mere curiosity as it lacks the flexibility to describe real stars. Instead, we reverse-engineer a new class of limb darkening law designed to produce elementary transits. Composed of double-poles and higher order poles, it effectively turns on near the limb, thereby allowing us to capture realistically sharp profiles there. Fused with the even-law, a hybrid of these two elementary solutions can deliver both accuracy and speed. Whilst this work lays out the mathematical arguments for a generalized hybrid law, our companion paper proposes three explicit realizations of it (hybrid2, hybrid4 \& hybrid5) along with tabulated coefficients calibrated to stellar atmosphere models. Of these, our two-parameter hybrid2 law matches the popular quadratic law in accuracy, and likewise our four-parameter hybrid4 law matches the popular non-linear law. We provide code which implements these in \texttt{C++}, \texttt{Python}, \texttt{IDL}, \texttt{Julia} and \texttt{Fortran}, with tests and examples of usage.
\end{abstract}

\keywords{Transit photometry(1709) --- Limb darkening(922) --- Oblateness(1143)}


\section{Introduction}
\label{sec:intro}

A ubiquitous problem in the study of transiting exoplanets is the need for an accurate yet computationally cheap light curve model. One might argue that the focus on a computationally fast algorithm is blunted by Moore's Law \citep{moore:1975}, but this is countered by the explosion of exoplanet discoveries \citep{lund:2021}, the widespread adoption of inherently costly Bayesian inference methods \citep{parviainen:2018}, and the broader drive towards detailed characterization of these worlds from precise observations \citep{kempton:2024}.

The computational cost of a transit model will, in general, be conditional upon what kinds of simplifying physical assumptions one is willing to make. With the exception of transit detection algorithms (e.g. Box-fitting Least Squares algorithm; \citealt{kovacs:2002}), an almost universal assumption is that the stellar disk occulted by the planet exhibits a radially symmetric intensity profile, i.e. limb darkening\footnote{Although in principle this also could include limb brightening, see \citet{schlawin:2010}.}. Indeed, even the very first exoplanet transits ever reported show evidence for a curved in-transit morphology, characteristic of limb darkening \citep{henry:2000,charbonneau:2000}.

To date, the most widely used transit model\footnote{Several code implementations of this solution exist, such as \batman\ \citep{batman:2015}, \pytransit\ \citep{pytransit:2015} and \tap\ \citep{tap:2012}.} of a limb darkened star is that of \citet{mandel:2002}. In that work, the authors consider an opaque, dark spherical planet eclipsing a limb darkened spherical star described by an intensity profile given by

\begin{align}
I(\mu) &= 1 - \sum_{i=1}^4 c_i (1-\mu^{i/2}),
\label{eqn:nonlin}
\end{align}

where $\mu=\sqrt{1-r^2}$ and $0 \leq r\leq 1$ is the normalized radial co-ordinate on the stellar disk. This particular limb darkening ``law'' (as they are typically referred to) is usually dubbed the ``non-linear law'', but of course any number of functional forms could be invoked here. \citet{mandel:2002} appear to choose this non-linear law motivated by the previous work of \citet{claret:2000}, who reported that such a law provided excellent agreement to simulated intensity profiles produced using 1D stellar atmosphere models. Crucially, \citet{mandel:2002} did not pick such a law because it makes the mathematics of the transit light curve derivation attractive. Indeed, the non-linear law leads to a transit described by hypergeometric functions, which are costly to evaluate. Ultimately, there is no guarantee of a simple solution since the calculation requires integrating the portion of the stellar disk occulted by a planet versus the entire disk integral. Of course, one might hope that these integrals would simplify to computationally cheap elementary functions, but unfortunately this does not occur with the \citet{claret:2000} non-linear law.

However, \citet{mandel:2002} did identify\footnote{
We also note that \citet{mandel:2002} presented a purely elementary transit solution in the limiting case of a small planet, but in practice the accuracy is severely diminished, reaching percent level for Jupiter-Sun transits.
} that dropping the half-power terms in Equation~(\ref{eqn:nonlin}) removed the hypergeometric functions (a so-called ``quadratic law''). One was still confronted with elliptic integrals, but these were much cheaper to evaluate. As a result, the quadratic law has become the de facto treatment in the field for a quarter-of-a-century. But the accuracy of inferences made using the quadratic law has come under repeated and sustained criticism for over a decade now \citep{espinoza:2015,espinoza:2016,keers:2024,coulombe:2024}.

Certainly alternative approaches have been proposed, but a recurring theme in these works is that, whilst they can indeed improve upon accuracy, they rarely compete with the quadratic law's raw speed without sacrificing exactness\footnote{This is also compounded by the convenient dimensional compactness of the quadratic law, requiring just two coefficients.}. For example, \citet{gimenez:2006} criticized the \citet{mandel:2002} solution on the grounds that their equations differ for each limb darkening law, and instead invoked a polynomial law of arbitrary order in $\mu$. The cost of this generality is that the transit light curve is evaluated as an infinite series of Jacobi polynomials; i.e. the solution is analytic but it's not closed-form, unlike \citet{mandel:2002}. In practice, this series must be truncated, thereby losing exactness.

It's interesting to note that the quadratic law solution of \citet{mandel:2002} decomposes into a contribution from the $\mu$ term, which involves elliptic integrals, and one from the $\mu^2$ term, which involves only elementary functions, although this distinction was not originally remarked upon. \citet{abubekerov:2013} later stated this explicitly though, which they rederived by integrating several commonly used limb darkening laws in polar co-ordinates and then by parts in $r^2$. We note that whilst \citet{mandel:2002}, \citet{gimenez:2006} and \citet{abubekerov:2013} all framed their integrations as initially 2D integrals, \citet{pal:2012} appears to be first to realize (within the transit community\footnote{Green's theorem had been used in other related fields already, for example microlensing \citep{gould:1997,dominik:1998}.}) that Green's theorem could re-frame these as 1D integrals.

Returning to the $\mu^2$ elementary solution, a remarkable result is that it isn't limited to the $\mu^2$ term but actually encompasses all $\mu^{2i}$ terms for non-negative integer $i$. \citet{agol:2020} re-visited the limb darkened transit for an arbitrary order polynomial law using Green's theorem (building upon earlier work by \citealt{luger:2019}) and this work implicitly contains said result in the case of a spherical planet. This can be seen from the fact their recursion formula for the even-$\mu$ terms (their Equations~74 \& 75) begins from elementary integrals (their Equations~77 \& 78) and never couples to the odd terms (which contain the elliptic integrals).

In the absence of an elementary transit solution, one might instead turn to numerical integration and numerous packages offer this alternative. Indeed, before \citet{mandel:2002}, this was the standard approach for eclipsing binaries \citep{nelson:1972,popper:1981}, and it remains so in packages such as \jktebop\ \citep{southworth:2008} and \ellc\ \citep{maxted:2016}. As a recent example, \citet{parviainen:2020} leverages pre-computation, interpolation and GPUs in their \roadrunner\ package to produce transits with arbitrary limb darkening laws at impressive speeds.

If spherical planets weren't enough of a headache, the situation is even worse for the nascent but rapidly growing field of oblate planet transits. Here, the disk of the planet becomes an ellipse adding extra complexity. Early papers on oblate planet transits simply performed the brute force 2D integrals numerically, such as \citet{barnes:2003} who used Romberg's method, \citet{carter:2010} who appended Monte Carlo integration onto the \citet{mandel:2002} solution, and later the \ellc\ package \citep{maxted:2016}, which uses 2D Gauss–Legendre integration.

However, the original insight of \citet{pal:2012} should apply equally well to oblate planets and spherical ones; in principle, these 2D integrals could be reduced to 1D, thereby expediting their calculation. As is so often true in science, four teams independently demonstrated this at around the same time: \citet{squishy:2024} (implemented in \squishy), \citet{jojo:2025} (implemented in \jojo), \citet{lantern:2025} (implemented in \lantern) and \citet{eclipsoid:2025} (implemented as \eclipsoid).

As noted earlier, in the case of spherical planets, the $\mu^{2i}$ term integrals produce transits described solely in elementary functions \citep{agol:2020}, whereas the odd-powered term resisted this. Remarkably, \citet{jojo:2025} found the same to be true of the $\mu^2$ term for oblate planets too. Indeed, in \jojo, the contribution of the $\mu^2$ term is calculated using elementary functions, whereas \squishy, \lantern\ and \eclipsoid\ all use numerical integration instead. However, even if an oblate transit could be expressed using elementary functions for an arbitrary even-powered law (not proven in \citet{jojo:2025} but a point we show later in Section~\ref{sub:evenLD}), it's not particularly useful because such a law inherently lacks the ability to capture the sharp intensity dropoffs often seen near the limb in model atmospheres \citep{claret:2000}, as we prove in Section~\ref{sub:dIdr}.

For both spherical and oblate planets, the fact that even-powered limb darkening laws manifest elementary solutions is tantalizing, but clearly another basis set needs to be added into the mix if we hope to both accurately model real transits \textit{and} keep the solution strictly elementary. As we have seen, that basis set cannot be the odd powers of the polynomial law - something new is needed. In this work, we present a solution to this problem by expressing the integrand in rational functions that yield elementary functions - a set of functions described by double-poles and higher order poles. Fused with the even-powered basis, this produces a hybrid limb darkening law capable of both matching realistic stellar atmospheres at a level comparable to the four-parameter non-linear law \citep{claret:2000}, but also producing a solution that is strictly composed of elementary functions.

In Section~\ref{sec:poly}, we first show how an oblate planet transit over a star described with even-powered polynomial limb darkening manifests a light curve expressed purely in terms of elementary functions, but why this doesn't work for the odd-powers. In Section~\ref{sec:hybrid}, we reverse engineer a new class of limb darkening law that produces elementary solutions, and fuse it with the even-powers to create a generalized hybrid law. In Section~\ref{sec:discussion}, we comment on the utility of our solution, the agreement with realistic intensity profiles, and introduce a companion paper with hybrid law coefficients calibrated to atmosphere models, as well as providing transit drivers implementing our solution.

\section{Polynomial Limb Darkening}
\label{sec:poly}

\subsection{Leveraging Green's Theorem}
\label{sub:green}

To begin, consider we have a star that is circular in projection and that circular region is given by $\mathcal{S}$. The star is centred at the origin and we define all lengths in units of the stellar radius. We use the Cartesian co-ordinates $x$ and $y$, such that radial separations from the centre are given by $r = \sqrt{x^2+y^2}$ and for convenience we define $s \equiv r^2$. Finally, in polar co-ordinates, one may write that $x=r\cos\theta$ and $y=r\sin\theta$ where $\theta$ is the polar angle about the stellar centre.

\begin{figure}
\begin{center}
\includegraphics[width=\columnwidth,angle=0,clip=true]{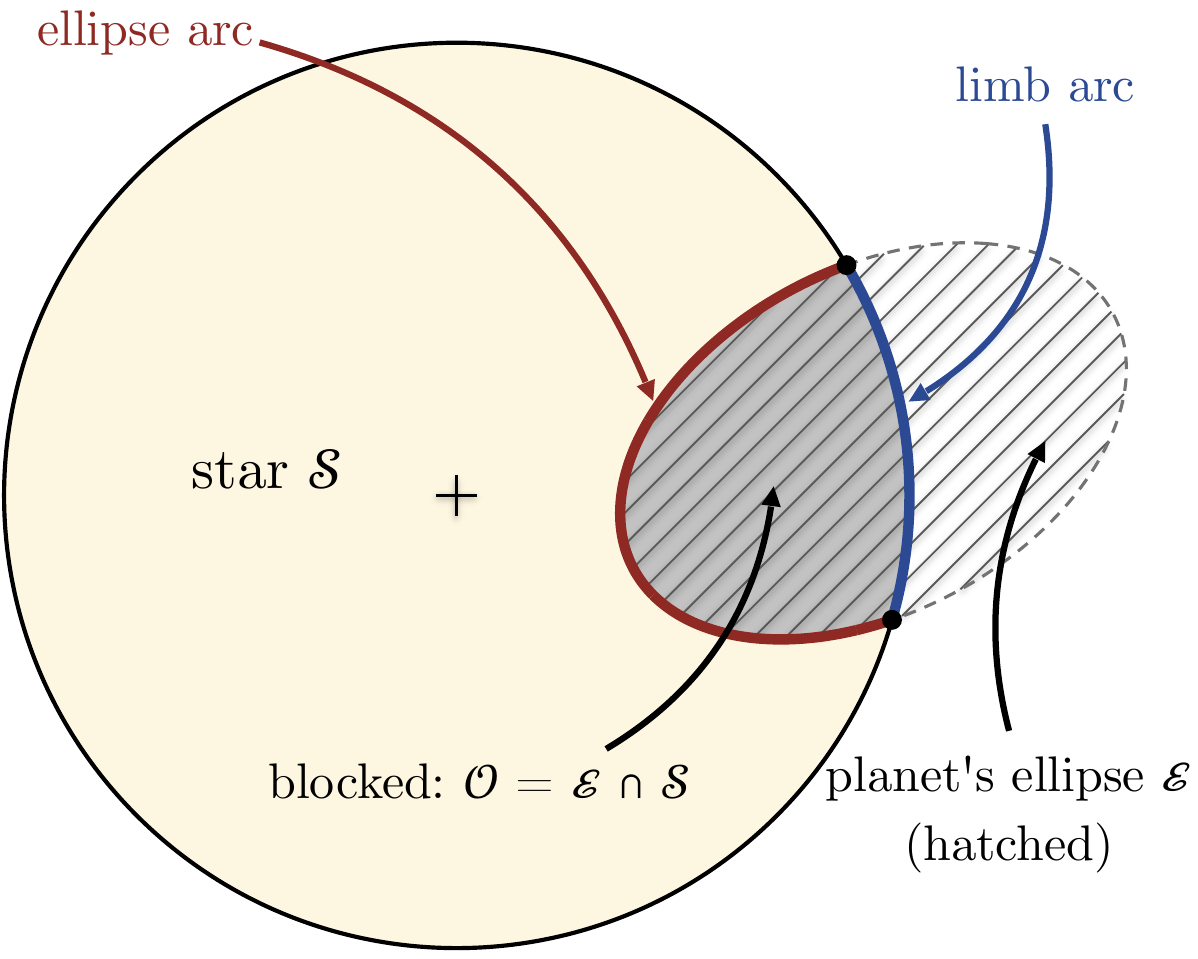}
\caption{
Cartoon depicting the system geometry. The blocked region $\mathcal{O}$ (grey) is where the planet's ellipse $\mathcal E$ (hatched) intersects the star's disk $\mathcal{S}$. In this particular configuration, the region is bounded by an arc of the planet's ellipse lying inside the star (red) and an arc of the stellar limb lying inside the planet (blue). Green's theorem allows us to turn the blocked flux into an integral around this boundary.
}
\label{fig:setup}
\end{center}
\end{figure}

Consider we have a dark occultor which has an elliptical shape in projection, defined by region $\mathcal{E}$. The occulted region of the star is therefore defined as the intersecting region $\mathcal{O} = \mathcal{E} \cap \mathcal{S}$, as depicted in Figure~\ref{fig:setup}.

The transit light curve is defined in what follows as the relative brightness of the star with an occultor versus without, and is thus given by

\begin{align}
F &= 1 - \frac{\Delta F}{F_{\star}},
\end{align}

where stellar brightness and occulted component are given by


\begin{align}
F_{\star} &= \iint_{\mathcal{S}} I\,\dd A,\\
\Delta F  &= \iint_{\mathcal{O}} I\,\dd A.
\label{eqn:DeltaF}
\end{align}

In what follows, we strictly assume that $I(r)$ is a radially symmetric intensity profile accommodating for limb darkening (but not gravity darkening). Following \citet{pal:2012}, one may employ Green's Theorem in order to convert these double integrals into line integrals. Green's Theorem tells us that, over some region $\mathcal{R}$, one may write

\begin{align}
\iint_{\mathcal{R}} \Big( \frac{\partial\mathbb{Q}}{\partial x} - \frac{\partial\mathbb{P}}{\partial y} \Big) \dd A &= \oint_{\bound\mathcal{R}} \big( \mathbb{P}\,\dd x + \mathbb{Q}\,\dd y\big),
\label{eqn:green}
\end{align}

where $\bound\mathcal{R}$ is the closed curve bounding $\mathcal{R}$, we have chosen the convention that $\bound\mathcal{R}$ is traversed counter-clockwise, and $\mathbb{P}(x,y)$ and $\mathbb{Q}(x,y)$ are any smooth functions of position. The left-hand side of Equation~(\ref{eqn:green}) has the same form as the right-hand side of Equation~(\ref{eqn:DeltaF}), so we can make them equal by choosing $\mathbb{P}$ and $\mathbb{Q}$ such that

\begin{align}                                                   
\frac{\partial\mathbb{Q}}{\partial x} - \frac{\partial\mathbb{P}}{\partial y} &= I.
\label{eqn:requirement}
\end{align}

With this replacement, the occultor flux integral is reduced to $\Delta F = \oint_{\bound\mathcal{O}} (\mathbb{P}\,\dd x + \mathbb{Q}\,\dd y)$. Equation~(\ref{eqn:requirement}) represents a single equation containing two unknown functions, and so in truth many possible choices of $(\mathbb{P},\mathbb{Q})$ may satisfy it, all of which would yield the same $\Delta F$. Here, our goal is to choose one that makes the stellar limb contribution tractable for every $I(s)$. Since $I$ depends only on $s$ in our setup, then a natural choice is
 
\begin{equation}
\mathbb{P} = -h(s)\,y,\qquad \mathbb{Q} = h(s)\,x,
\label{eqn:gauge}
\end{equation}
  
where $h$ is a function of $s$ alone, and is to be determined. This gives

\begin{align}
\mathbb{P}\,\dd x + \mathbb{Q}\,\dd y &= h(s)\,(x\,\dd y-y\,\dd x),\nonumber\\
\qquad&= h(s)\,r^2\,\dd \theta,
\end{align}

where the second line exploits the fact that $(x\,\dd y-y\,\dd x)=r^2\,\dd \theta$, which can be shown by taking derivatives of $x=r\cos\theta$ and $y=r\sin \theta$ with the chain rule.

A useful simplification already emerges at this stage. One can see that at the limb $r=1$, and so an arc running from angle $\theta_1$ to $\theta_2$ contributes $h(1)\,(\theta_2-\theta_1)$, which depends on $I$ only through the single number $h(1)$. Next, starting from Equation~(\ref{eqn:gauge}), one may write that

\begin{align}
\frac{\partial\mathbb{Q}}{\partial x} &= h + x \frac{\dd h}{\dd s} \frac{\partial s}{\partial x},\nonumber\\
\qquad&= h + 2 x^2 \frac{\dd h}{\dd s},
\end{align}

and

\begin{align}
\frac{\partial\mathbb{P}}{\partial y} &= -h - y\,\frac{\dd h}{\dd s}\,\frac{\partial s}{\partial y},\nonumber\\
\qquad&= -h - 2 y^2\,\frac{\dd h}{\dd s},
\end{align}

and thus Equation~(\ref{eqn:requirement}) becomes

\begin{align}                                                   
I(s) &= 2 \Big(h + x^2\,\frac{\dd h}{\dd s} + y^2\,\frac{\dd h}{\dd s}\Big),\nonumber\\
\qquad&= 2 \Big(h + s\,\frac{\dd h}{\dd s}\Big),\nonumber\\
\qquad&=2 \frac{\mathrm d}{\mathrm ds} \big(s\,h(s)\big).
\label{eqn:requirement2}
\end{align}

The above is a first-order differential equation for $s\,h$. Integrating from the stellar centre, $s=0$,

\begin{align}
s\,h(s) &= \frac{1}{2} \int_0^{s} I(s')\,\dd s',
\end{align}

We integrate from $s=0$ because $h$ must remain finite at the origin: any other lower limit would add a term proportional to $\nicefrac{1}{s}$ to $h$, making $(\mathbb{P},\mathbb{Q})$ singular at the stellar centre, which we must avoid since the planet can indeed cover the stellar centre. Hence

\begin{align}
h(s) &= \frac{1}{2s}\int_0^{s} I(s')\,\dd s'.
\label{eqn:h}
\end{align}

As a sanity check, if we have a uniform star ($I=1$), then Equation~(\ref{eqn:h}) becomes $h=\nicefrac{1}{2}$. In such a case, the stellar flux, whose boundary is the full limb ($\theta=0\to2\pi$ at $r=1$), is $F_{\star} = 2\pi\,h(1)=\pi$ i.e. the area of the unit disc, as expected. For non-uniform stars, we obtain

\begin{align}
F_{\star} &= 2\pi\,h(1),\nonumber\\
\qquad&= \pi\int_0^1 I(s')\,\dd s'.
\label{eqn:Fstar}
\end{align}

Another special case is the limb arc. Previously, we showed that the limb-arc component depends only upon $h(1)$ and now we can write that $h(1) = \nicefrac{1}{2} \int_{0}^{1} I(s')\,\dd s'$. Returning to $\Delta F$, we can now write

\begin{align}
\Delta F =& \overbrace{ \sum_m \int_{ \text{limb arc }m } h(s)\,(x\,\dd y-y\,\dd x) }^{=h(1) \sum_m ( \theta_{m,2} - \theta_{m,1} )} \nonumber\\
\qquad + &\sum_n \int_{ \text{ellipse arc }n } h(s)\,(x\,\dd y - y\,\dd x),
\label{eqn:master}
\end{align}

where we have generalized $\partial\mathcal{O}$ to be comprised of $m$ limb arcs and $n$ ellipse arcs (either of which could be zero for certain geometries). This result reveals that the limb arcs are far simpler to calculate and our attention now turns to the ellipse arcs.

To make progress, we first note that since $I$ depends only on $r$, then one may rotate the $(x,y)$ axes about the stellar centre without changing $\Delta F$. We rotate them so that the ellipse's principal axes are parallel to the $x$ and $y$ axes. In this frame, the ellipse has semi-axes $a$ (parallel to $x$) and $b$ (parallel to $y$), and its centre is at some offset $(x_0,y_0)$ from the stellar centre. By introducing the eccentric anomaly ($\phi$) to trace out the ellipse's perimeter\footnote{
$\phi$ is the polar angle of the corresponding point on the circle of radius $a$ obtained by stretching the ellipse in $y$ by $a/b$. It is not the polar angle $\theta$ about the star, and it increases counter-clockwise.
}, the ellipse is now defined by

\begin{equation}
x = x_0 + a\cos\phi,\qquad y = y_0 + b\sin\phi.
\label{eqn:phi}
\end{equation}

Since $\dd x = -a\sin\phi\,\dd \phi$ and $\dd y = b\cos\phi\,\dd \phi$, then the ellipse arc integrand (Equation~\ref{eqn:master}) becomes

\begin{align}
x\,\dd y - y\,\dd x = \underbrace{ \big[ (x_0+a\cos\phi)b\cos\phi + (y_0+b\sin\phi)a\sin\phi \big] }_{=W(\phi)} \dd \phi
\end{align}

where we have introduced

\begin{align}
W(\phi) &= a b + b x_0 \cos\phi + a y_0 \sin\phi.
\label{eqn:W}
\end{align}

One may now re-write Equation~(\ref{eqn:master}) as

\begin{align}
\Delta F = h(1) \sum_m \big( \theta_{m,2} - \theta_{m,1} \big) + \sum_n \int_{ \phi_{n,1} }^{ \phi_{n,2} } h\big(s(\phi)\big) W(\phi)\,\dd \phi,
\label{eqn:master2}
\end{align}

where $\phi_{n,1}$ and $\phi_{n,2}$ are the start and end of arc $n$, with $\phi_{n,2}>\phi_{n,1}$ in the counter-clockwise direction. To evaluate $h(s)$ along the ellipse, we need $s$ as a function of $\phi$. Noting that $s=x^2+y^2$ and using Equation~(\ref{eqn:phi}), one may write that

\begin{align}
s(\phi) =& \overbrace{x_0^2+y_0^2+\tfrac{a^2+b^2}{2}}^{=A} + \overbrace{2ax_0}^{=B}\cos\phi \nonumber\\
\qquad& + \underbrace{2by_0}_{=C}\sin\phi + \underbrace{\tfrac{a^2-b^2}{2}}_{=D}\cos2\phi .
\label{eqn:s}
\end{align}

%

\subsection{Even-power polynomial limb darkening}
\label{sub:evenLD}

Writing $\mu=\sqrt{1-r^2}$ (i.e. $\mu^2 = 1-s$), let us consider a limb darkened intensity profile described as

\begin{align}
\frac{I(\mu)}{I_0} &= c_0 + c_2 \mu^2 + c_4 \mu^4 + \ldots,\nonumber \\
\qquad&= \sum_{i=0}^N c_{2i} \mu^{2i},\nonumber \\
\qquad&= \sum_{i=0}^N c_{2i} (1-s)^i,\nonumber \\
\qquad&= \sum_{l=0}^N d_l s^l,
\label{eqn:Ieven}
\end{align}

where $c_{2i}$ are limb darkening coefficients in the $\mu^{2i}$ basis, which we re-write using $d_l$ as coefficients of a polynomial of degree $N$ in $s$. Converting between them using binomial theorem yields

\begin{align}
d_l &= (-1)^l \sum_{i=l}^{N} c_{2i} \binom{i}{l}, \\
c_{2i} &= (-1)^i \sum_{l=i}^{N} d_l \binom{l}{i}.
\end{align}

Imposing $I(\mu=1) = I_0$ sets $\sum_i c_{2i}=1$ and $d_0=1$. Since $F=1-\Delta F/F_{\star}$ depends only on the ratio, $I_0$ cancels, and we set $I_0=1$ in what follows. We note that Equation~(\ref{eqn:Ieven}) is a polynomial in $\mu$ (equivalently in $1-\mu$) of the kind used by \citet{agol:2020}, but with only even powers of $\mu$. Substituting the last line of Equation~(\ref{eqn:Ieven}) into Equation~(\ref{eqn:h}), we obtain

\begin{align}
h(s) &= \frac{1}{2s} \int_{0}^{s} I(s')\,\dd s',\nonumber\\
\qquad&= \frac{1}{2s} \int_{0}^{s} \sum_{l=0}^N d_l s'^l\,\dd s',\nonumber\\
\qquad&= \frac{1}{2s} \sum_{l=0}^{N} \frac{d_l}{l+1}\,s^{l+1},\nonumber\\
\qquad&=  \frac{1}{2} \sum_{l=0}^{N} \frac{d_l}{l+1}\,s^l.
\label{eqn:hseries}
\end{align}

Recall from Equation~(\ref{eqn:master2}) that $\Delta F$ contains a series of ellipse arc integrals, whose integrand is given by $h W$, which we can now expand as

\begin{align}
h\big( s(\phi) \big) W(\phi) &= \frac{1}{2} \sum_{l=0}^{N} \frac{d_l}{l+1} \big[s(\phi)\big]^l W(\phi).
\end{align}

We also recall that $W(\phi) = a b + b x_0 \cos\phi + a y_0 \sin\phi$ (Equation~\ref{eqn:W}) and $s(\phi) = A+B\cos\phi+C\sin\phi+D\cos2\phi$ (Equation~\ref{eqn:s}). Accordingly, the integrand is now an explicit function of $\phi$ with each ellipse arc contributing its integral from $\phi_{n,1}$ to $\phi_{n,2}$. We note that $W(\phi)$ contains a constant plus some trigonometric terms of a base frequency (frequency 1), and $s(\phi)$ contains a constant plus trigonometric terms of frequency 1 and a doubled frequency (frequency 2). Each factor of $s$ raises the highest frequency by at most 2, and so $s^l$ has highest frequency of at most $2l$. Multiplying this by $W$ raises it by at most 1 more, and so $s^l W$ contains frequencies of at most $2l+1$. Thus, for a sum over $l \le N$, the highest frequency is no greater than $2N+1$. This realization allows us to re-write $h W$ as a Fourier series.

Before formalizing this Fourier series, it's convenient to switch from trigonometric terms to complex exponentials using Euler's identity. Using $\cos(j\phi) = \tfrac{1}{2}(e^{ \ii j \phi } + e^{ -\ii j \phi })$ and $\sin(j\phi) = \tfrac{1}{2\ii} (e^{ \ii j \phi }-e^{ -\ii j \phi })$, a real harmonic of frequency $j$ is a combination of $e^{ +\ii j \phi }$ and $e^{ - \ii j \phi }$. A sum of harmonics up to $j = 2N + 1$ can therefore be written with exponentials from $-(2N+1)$ to $+(2N+1)$, where the negative terms are not new harmonics. In this form, we have

\begin{align}
h\big( s(\phi) \big) W(\phi) &= \sum_{j=-(2N+1)}^{2N+1} q_j e^{ \ii j \phi},
\label{eqn:hs}
\end{align}

where the $q_j$ are complex coefficients, and since the integrand is real, $q_{-j}=\overline{q_j}$. Our task is now to evaluate the $q_j$ coefficients, which requires us to first write $s$ and $W$ in the same form:

\begin{align}
s &= \sum_{j=-2}^{2} S_j e^{ \ii j \phi },\\
W &= \sum_{j=-1}^{1} W_j e^{ \ii j \phi }.
\end{align}

Equating these to Equations~(\ref{eqn:W}) \& (\ref{eqn:s}) with Euler's identity, one finds $S_0=A$, $S_{\pm1} = \tfrac{1}{2} (B \mp \ii C)$, $S_{\pm2} = \tfrac{1}{2}D$, $W_0 = a b$, $W_{\pm1} = \tfrac{1}{2}(b x_0 \mp \ii a y_0)$. The product of two such series is itself another series, with coefficients determined using convolution\footnote{
Since $e^{\ii k \phi}e^{\ii k' \phi} = e^{\ii (k+k') \phi}$, the terms with $k+k'=j$ contribute to the coefficient of $e^{\ii j \phi}$, and $k'=j-k$ there.
}:

\begin{align}
\Big( \sum_k f_k e^{\ii k \phi} \Big) \Big( \sum_{k'} g_{k'} e^{\ii k' \phi} \Big) = \sum_j \Big( \sum_k f_k g_{j-k} \Big) e^{\ii j \phi},
\label{eqn:convolution}
\end{align}

where $f_k$ and $g_{k'}$ are the coefficients of the two series. In this way, we can recursively compute the $s^l$. To do so, we first recognize that $s^l$ is itself another Fourier series of the form

\begin{align}
s^l &= \sum_{j=-2l}^{2l} S^{(l)}_j e^{ \ii j \phi },
\label{eqn:sl}
\end{align}

where $S^{(l)}_j$ is the coefficient of $e^{\ii j\phi}$ in $s^l$ (such that $S^{(1)}_j = S_j$) and is zero for $|j|>2l$, and the parenthesised superscript is a label, not an exponent. For $l=0$ the sum in Equation~(\ref{eqn:sl}) has the single term $j=0$, namely $S^{(0)}_0\,e^{0}=S^{(0)}_0$. Since $s^0=1$, this gives $S^{(0)}_0=1$, and all other $S^{(0)}_j=0$.

Writing $s^{l+1} = s \cdot s^l$ and applying Equation~(\ref{eqn:convolution}) with $f_k = S_k$ and $g_{k'} = S^{(l)}_{k'}$, we obtain the recursive relation

\begin{align}
S^{(l+1)}_j &= \sum_k S_k\,S^{(l)}_{j-k},
\end{align}

which holds for all $j$, with the convention that $S^{(l)}_{j-k}=0$ outside $|j-k|\le 2l$.

We also re-write $h(s)$ in this new form. Plugging Equation~(\ref{eqn:sl}) into our $h(s)$ expression (Equation~\ref{eqn:hseries}), one obtains

\begin{align}
h\big(s(\phi)\big) &= \frac{1}{2} \sum_{l=0}^{N} \frac{d_l}{l+1}\,[s(\phi)]^l \nonumber\\
\qquad&= \frac{1}{2} \sum_{l=0}^{N} \frac{d_l}{l+1} \sum_j S^{(l)}_j\, e^{\ii j \phi},\nonumber\\
\qquad&= \sum_j \underbrace{\Big[\frac{1}{2} \sum_{l=0}^{N} \frac{d_l}{l+1}\,S^{(l)}_j \Big]}_{=H_j} e^{\ii j \phi},
\end{align}

where we have defined $H_j$ as the Fourier coefficients of $h\big(s(\phi)\big)$, nonzero only for $|j|\le2N$. Finally, we can apply the convolution theorem again to Equation~(\ref{eqn:hs}) for $q_j$:

\begin{align}
\sum_{j=-(2N+1)}^{2N+1} q_j e^{\ii j \phi} &= h\big(s(\phi)\big)\,W(\phi),\nonumber\\
\qquad &= \Big( \sum_k H_k e^{\ii k \phi}  \Big) \Big( \sum_{k'=-1}^{1} W_{k'} e^{ \ii k' \phi } \Big),\nonumber\\
\qquad &= \sum_{j=-(2N+1)}^{2N+1} \Big( \sum_k H_k\,W_{j-k} \Big) e^{\ii j \phi},\nonumber\\
\implies q_j &= \sum_k H_k\,W_{j-k},\qquad |j|\le 2N+1.
\end{align}

From Equation~(\ref{eqn:master2}), we have

\begin{align}
\Delta F &= \overbrace{h(1) \sum_m \big( \theta_{m,2} - \theta_{m,1} \big)}^{=\alpha} + \sum_n \int_{ \phi_{n,1} }^{ \phi_{n,2} } h\big(s(\phi)\big) W(\phi)\,\dd \phi,\nonumber\\
\qquad&= \alpha + \sum_n \int_{ \phi_{n,1} }^{ \phi_{n,2} } 
\sum_{j=-(2N+1)}^{2N+1} q_j e^{\ii j \phi}\,\dd \phi,\nonumber\\
\qquad&= \alpha + \sum_n \sum_{j=-(2N+1)}^{2N+1} \underbrace{ \int_{ \phi_{n,1} }^{ \phi_{n,2} } q_j e^{\ii j \phi}\,\dd \phi }_{=\Psi_{n,j}}.
\end{align}

where $\alpha$ is substituted in place of the limb arcs and the integral term is given by

\begin{equation}
\Psi_{n,j} =
\begin{cases}
q_0\,(\phi_{n,2} - \phi_{n,1})  & \text{if } j=0 ,\\
\frac{q_j}{\ii j}\,\Big( e^{\ii j\phi_{n,2}}-e^{\ii j \phi_{n,1}} \Big)  & \text{otherwise}.
\end{cases}
\end{equation}

This establishes that the transit of a planet with an elliptical projection in front of a star with an even-powered polynomial limb darkening law can be described as a function $\Delta F(t)$ composed of purely elementary functions. The significance of this result really pertains to computational speed. In this case, there is no need for numerical integration or integral terms, such as elliptical integrals or hypergeometrics as appear in the seminal \citet{mandel:2002} solution for example. However, it's obviously a inherently restrictive choice of limb darkening law (unlike \citealt{mandel:2002}), and we discuss the consequences of this later in Section~\ref{sub:oddLD}. However, as stated, our prescription still requires solutions for the ellipse and limb arc end points, which we turn to now.

\subsection{Arc End Points}
\label{sub:arcends}

To close the loop, we discuss the calculation of the arc end points, $\theta_{m,1}$, $\theta_{m,2}$, $\phi_{n,1}$ and $\phi_{n,2}$. The planet's edge intersects the stellar limb when $s(\phi)=1$. In the notation of this work (see Equation~\ref{eqn:s}), that condition corresponds to

\begin{align}
A - 1 + B\cos\phi + C\sin\phi + D\cos2\phi = 0,
\label{eqn:prequartic}
\end{align}

which we need to solve for $\phi$. If we set $t=\tan(\phi/2)$, then $\cos\phi=\tfrac{1-t^2}{1+t^2}$, $\sin\phi=\tfrac{2t}{1+t^2}$, and $\cos2\phi=2\cos^2\phi-1$. Now, multiplying Equation~(\ref{eqn:prequartic}) through by $(1+t^2)^2$ gives a quartic in $t$:

\begin{align}                                                                                             
&(A-1-B+D)\,t^4 + 2C\,t^3 + (2A-2-6D)\,t^2\nonumber\\
\qquad& + 2C\,t + (A-1+B+D) = P(t).
\label{eqn:quartic}
\end{align}

where $P(t)$ is a quartic equation that we must solve for $P(t)=0$ using a quartic solver, such as Ferrari's method. An ellipse and a circle cross at most four times, corresponding to the four possible real quartic roots.

After solving Equation~(\ref{eqn:quartic}), each real root gives $\phi=2\arctan t$, mapped into $[0,2\pi)$ by adding $2\pi$ onto negative values. If the leading coefficient vanishes (producing a cubic), this means that $(A-1-B+D)=0$, which is equivalent to $s(\pi)-1=0$ and thus such a case means that we must add $\phi=\pi$ as the extra crossing.

Next, one would sort the crossings in increasing $\phi$. Between two consecutive crossings $s(\phi)-1$ cannot change sign, so the arc lies either entirely inside the star ($s<1$) or entirely outside ($s>1$). By evaluating $s$ at an interior point, such as $\phi_{\rm mid}=\tfrac12(\phi_1+\phi_2)$, one may determine which is true. For the arc running from the last crossing back to the first, one may use $\phi_{\mathrm{mid}}=\tfrac{1}{2}(\phi_{\mathrm{last}}+\phi_{\mathrm{first}}+2\pi)$. The arcs satisfying $s<1$ are the $n$ ellipse arcs (since they are inside the stellar disk). Their corresponding bounding crossings are $\phi_{n,1}$ and $\phi_{n,2}$, which provide the ranges used in $\Psi_{n,j}$.

Each crossing $\phi_i$ is also a point on the limb and thus can be used to find $\theta_i$. In Cartesian co-ordinates, $(x_i,y_i)=(x_0+a\cos\phi_i,y_0+b\sin\phi_i)$ and thus we can calculate $\theta_i=\mathrm{atan2}\big( y_i,\ x_i \big)$. Equipped with our list of $\theta_i$ solutions, they should be first sorted in increasing order and then, for each consecutive pair\footnote{including the last to the first with $+2\pi$}, one may test the limb point at the midpoint, $\theta_{\mathrm{mid}}$. If $\big((\cos\theta_{\mathrm{mid}}-x_0)/a\big)^2+\big((\sin\theta_{\mathrm{mid}}-y_0)/b\big)^2<1$, then that stretch of the limb lies inside the planet and is thus a limb arc $m$, with bounding angles $\theta_{m,1}$ (the first of the pair) and $\theta_{m,2}$ (the second, so $\theta_{m,2}>\theta_{m,1}$, applying $+2\pi$ where needed), giving $\alpha=h(1)\sum_m(\theta_{m,2}-\theta_{m,1})$.

We note that if the quartic has no real roots, then there are no crossings. In such a case, $s(\phi)-1$ has a constant sign around the whole ellipse. Accordingly, evaluating $s(0)$ distinguishes between the planet fully inside the star ($s(0)<1$) and the only two other possibilities - the star inside the planetary ellipse or no overlap between the two whatsoever ($s(0)>1$). To distinguish between those latter two, if the stellar centre lies inside the ellipse, such that $(x_0/a)^2+(y_0/b)^2<1$, then that means the star is fully inside the planet. Otherwise there is no overlap. Thus, the scenarios are i) planet inside the star, yielding one ellipse arc over $[0,2\pi]$, and $\alpha=0$, or, ii) star inside the planet, yielding no ellipse arcs, and $\alpha=2\pi h(1)$, which equals $F_{\star}$ so $F=0$, or, iii) no overlap, yielding $\Delta F = 0$.

\subsection{Odd-power polynomial limb darkening}
\label{sub:oddLD}

An even-powered limb darkening law is inherently restrictive. As shown later in Section~\ref{sub:dIdr}, the gradient at the limb ($r=1$) is given by $\dd I/\dd r = -2c_2$, irrespective of how many polynomial components are included. Since $c_2$ is also needed to be tuned to fit the entire intensity profile (not just the limb), there is little leverage here to capture the steep gradients often seen near the limb in modern stellar atmosphere simulations \citep{claret:2000}. Thus, as a standalone law, the even-powered limb darkening law is best described as ornamental: beautiful but completely impractical.

The obvious fix is to include the odd-powers, especially the $\mu^1$ term, which could alleviate some of this mismatch. However, it was by restricting ourselves to only even powers that $\mu$ in Equation~(\ref{eqn:Ieven}) turned $h(s)$ into a polynomial in $s$, and hence the integrand was a finite Fourier series. Consider a limb darkening law composed of just one odd term (any odd term) such that $I(\mu) = c_{1+2k} \mu^{1+2k}$, where $k$ is a non-negative integer defining which odd power is picked. Since $\sum_i c_i=1$ then the coefficient here equals unity and we can re-write this as $I(s)  = (1-s)^{k+1/2}$. Substituting into Equation~(\ref{eqn:h}) gives

\begin{align}
h(s) &= \frac{1}{2s} \int_0^s (1-s')^{k+1/2}\,\dd s',\nonumber\\
\qquad &= \frac{ 1-(1-s)^{k+1} \sqrt{1-s} }{ (2k+3) s }.
\label{eqn:hodd}
\end{align}

Recall from Section~\ref{sub:green} that we require $h$ to remain finite at the stellar centre and indeed $\lim_{s\to0} h(s) = \nicefrac{1}{2}$. The crucial takeaway from the above is that, in contrast to Equation~(\ref{eqn:hseries}), $h(s)$ is no longer a polynomial in $s$ but instead contains a square root. From Equation~(\ref{eqn:master2}), we know that we need to integrate $h W$ and so the question arises - how does this change affect the integral?

Recall from Section~\ref{sub:arcends} that the planet's edge intersects the stellar limb when $s(\phi)-1=0$. Re-using our earlier substitutions\footnote{
Specifically, $t=\tan(\phi/2)$, such that $\cos\phi=\tfrac{1-t^2}{1+t^2}$, $\sin\phi=\tfrac{2t}{1+t^2}$, and $\cos2\phi=2\cos^2\phi-1$.
} from Section~\ref{sub:arcends}, the left-hand side of this intersection condition can be re-expressed using Equation~(\ref{eqn:quartic}) as

\begin{align}
s - 1 &= \frac{P(t)}{(1+t^2)^2}.
\label{eqn:sidentity}
\end{align}

This identity is true along the entire ellipse, not just at the intersection points where $s-1=0$. The square root term in Equation~(\ref{eqn:hodd}) now becomes $\sqrt{1-s}=\sqrt{-P(t)}/(1+t^2)$, which is real on the arcs inside the star since $P(t)\le0$ there.

We can thus already see that, unless $1-s(\phi)$ is a perfect square, $\sqrt{1-s(\phi)}$ will not be a trigonometric polynomial, and thus $h\big(s(\phi)\big)W(\phi)$ does not form a finite Fourier expansion as we exploited previously. We therefore need to ask what kind of integral $\int h W \dd\phi$ becomes.

Since $t = \tan(\phi/2)$, then $\dd t/\dd \phi = \nicefrac{1}{2}(1+t^2)$, or equivalently\footnote{
We note that $t = \tan(\phi/2)$ is singular at $\phi=\pi$ ($t\to\pm\infty$). An arc that passes through $\phi=\pi$ is therefore integrated in two pieces, from $t_1$ to $+\infty$ and from $-\infty$ to $t_2$, which is fine since the integrand is smooth in $\phi$.
}
$\dd\phi = 2\,\dd t/(1+t^2)$. From Equation~(\ref{eqn:W}), we have

\begin{align}
W(\phi) &= a b + b x_0 \cos\phi + a y_0 \sin\phi,\nonumber\\
\qquad&= a b + b x_0\,\frac{1-t^2}{1+t^2} + a y_0\,\frac{2t}{1+t^2},\nonumber\\
\qquad&= \frac{Q}{1+t^2},
\end{align}

where $Q(t) = a b (1+t^2) + b x_0 (1-t^2) + 2 a y_0 t$ is a quadratic in $t$. Equation~(\ref{eqn:hodd}) also contains $1/s$. Re-arranging Equation~(\ref{eqn:sidentity}), we have

\begin{align}
\frac{1}{s} &= \frac{1}{1 + \frac{P}{(1+t^2)^2}} = \frac{(1+t^2)^2}{V(t)},
\end{align}

where we have used the substitution $V(t) \equiv (1+t^2)^2+P(t)$, which is a quartic in $t$.

Substituting $1-s=-P/(1+t^2)^2$, $\sqrt{1-s}=\sqrt{-P}/(1+t^2)$ and $1/s=(1+t^2)^2/V$ into $h$, and using $W\,\dd\phi = 2Q\,\dd t/(1+t^2)^2$, one obtains

\begin{align}
h\,W\,\dd\phi =& \Big( \frac{ 1-(1-s)^{k+1} \sqrt{1-s} }{ (2k+3) s } \Big) \Big( \frac{Q}{1+t^2}\Big) \Big( \frac{2\,\dd t}{1+t^2} \Big),\nonumber\\
\qquad=& \Bigg( \frac{ 1-\big[\tfrac{-P}{(1+t^2)^2}\big]^{k+1} \big[\tfrac{\sqrt{-P}}{1+t^2}\big] }{ (2k+3) } \frac{\cancel{(1+t^2)^2}}{V} \Bigg) \nonumber\\
\qquad& \times \Bigg( \frac{Q}{\cancel{1+t^2}}\Bigg) \Bigg( \frac{2\,\dd t}{\cancel{1+t^2}} \Bigg),\nonumber\\
\qquad=& \frac{2Q}{V} \Bigg( \frac{ 1-\big[\tfrac{-P}{(1+t^2)^2}\big]^{k+3/2} }{ (2k+3) }   \Bigg)\,\dd t,\nonumber\\
\qquad=& \frac{2}{(2k+3)} \frac{Q}{V} \Bigg( 1 - \frac{(-P)^{k+1}}{(1+t^2)^{2k+3}}\,\sqrt{-P}\Bigg)\,\dd t,
\end{align}

which we re-write as

\begin{align}
h\,W\,\dd\phi =& \big( R_0 + R_1 \sqrt{-P} \big)\,\dd t,
\end{align}

where we define $R_0$ and $R_1$ as a pair of rational functions in $t$ given by

\begin{align}
R_0(t) &\equiv \frac{2}{2k+3} \frac{Q}{V},\nonumber\\
R_1(t) &\equiv -R_0(t) \frac{(-P)^{k+1}}{(1+t^2)^{2k+3}}.
\end{align}

Since $Q$ is a quadratic in $t$ and $V$ is a quartic in $t$, then $R_0$ is a rational function that could be decomposed into partial fractions, which we could then integrate to yield logarithmic and arctangent terms. So, encouragingly, $\int R_0\,\dd t$ does yield elementary functions. Looking at $R_1$, it is also the ratio of two polynomials in $t$, but then multiplied by $\sqrt{-P}$ i.e. the square root of a quartic function. It is this term that plays a ruinous role in our hopes for an elementary solution.

If we write $R_1 \sqrt{-P} = R_1(-P)/\sqrt{-P}$, then the $R_1(-P)$ part is indeed rational and thus we have $\int(\text{rational in }t)\,\dd t/\sqrt{-P(t)}$. \citet{byrd:1971} tabulate the reduction of integrals of this form to elementary and algebraic terms \textit{plus} elliptic integrals of the first, second and third kind. In general, generic parameters lead to four distinct roots in $P(t)$, and thus these elliptic integrals of the first, second and third kind do not simplify to elementary functions \citep{ritt:1948}. Unless all their coefficients in the $R_1$ term vanish (which one does not expect for generic parameters), $\Delta F$ contains elliptic integrals and cannot be written in elementary functions.

We have thus seen that an even-powered limb darkening law yields elementary solutions and an odd-powered law yields elementary solutions plus elliptic integrals. A polynomial-based limb darkening law (e.g. \citealt{agol:2020}) is of course typically a mixture of these two, and since $h$ is linear in $I(\mu)$, then such a law yields an elementary contribution from the even terms plus the elliptic contribution above from each odd term. The underlying issue with odd terms is the square root of $1-s$ term that sits inside $h(s)$; something which is absent for even powers where $h$ is simply a polynomial in $s$. This suggests replacing the odd-powers with another limb-darkening law, one whose $h(s)$ is free of square roots, which we turn to in Section~\ref{sec:hybrid}.

\section{Hybrid Limb Darkening}
\label{sec:hybrid}

\subsection{Reverse Engineering a Limb Darkening Law}
\label{sub:engineering}

The result that an even-power limb darkening law led to an elementary solution rested upon the fact that $h$ was a polynomial in $s$. This, in turn, meant that $h\big(s(\phi)\big)W(\phi)$ was a finite Fourier series, i.e. a finite sum of harmonics $z^j$ with $z=e^{\ii\phi}$.

More generally, suppose that $h$ is instead a ratio of two polynomials in $s$. Since $s(\phi)$ and $W(\phi)$ are themselves finite sums of $z^j$, and $\dd\phi = \dd z/(\ii z)$, then the integrand $h\,W\,\dd\phi$ would also be a ratio of two polynomials in $z$ (times $\dd z$). The ratio of two polynomials can always be re-expressed as a sum of partial fractions, each of which will integrate to either a power of $(z-z_r)$ or $\log(z-z_r)$ where $z_r$ is a root of the denominator. All of these are elementary functions. Our argument here holds whenever $h(s)$ is rational (i.e. a ratio of two polynomials), and so we ask which intensity laws $I(\mu)$ produce such an $h$.

From Equation~(\ref{eqn:h}), recall we have $h(s) = J(s)/(2s)$, where we define $J(s) \equiv \int_0^s I(s')\,\dd s'$ such that $J(0)=0$. This reveals that $h$ is rational if, and only if, $J$ is rational. Consider formulating $I(s)$ in terms of partial fractions, of the form $1/(s-p)^l$ where $p$ is a pole position. So long as $l\ge2$, such a term will integrate to a rational function, whereas the $l=1$ simple-pole term (i.e. $1/(s-p)$) integrates to a logarithm (i.e. $\log(s-p)$). Therefore, we can say that $J$ will indeed be rational when $I$ is rational \textit{and} contains no simple-pole terms. Writing the pole position as $\varepsilon \equiv p-1$ and using $s=1-\mu^2$, we have $s-p=-(\mu^2+\varepsilon)$. Accordingly, the transit light curve will be composed of elementary functions if the intensity profile can be captured by the generalized form

\begin{align}
I(\mu) &= \underbrace{\sum_{i=0}^{N} c_{2i}\,\mu^{2i}}_{\text{even powers}} + \underbrace{ \sum_{\kappa} \sum_{l\ge2} \frac{\rho_{\kappa,l}}{(\mu^2+\varepsilon_{\kappa})^l} }_{\text{pole terms}},
\label{eqn:hybridgen}
\end{align}

where we have absorbed the signs into the coefficients. Since the intensity profile in Equation~(\ref{eqn:hybridgen}) mixes both the even-powers of a polynomial law with the (double and higher order) pole terms, we refer to it as the ``hybrid law'' of limb darkening in what follows.

\subsection{A Single Double-Pole Example}
\label{sub:doublepole}

One of the simplest realizations of Equation~(\ref{eqn:hybridgen}) is a single double-pole i.e. $l=2$ and $\kappa=1$. Consider the law $I(\mu) = \rho_{1,2}/(\mu^2+\varepsilon)^2 = \rho_{1,2}/(p-s)^2$ with $\varepsilon>0$. Here, the pole occurs at $s \to p=1+\varepsilon$, i.e. at a projected radius $r=\sqrt{1+\varepsilon}>1$, outside the stellar disk. Across the disk, $I(\mu)$ remains smooth and finite, but for small $\varepsilon$ it varies steeply close to the limb, and can therefore mimic the sharp limb fall-off often seen in atmosphere models. Substituting into Equation~(\ref{eqn:h}),

\begin{align}
h(s) &= \frac{\rho_{1,2}}{2s}\int_0^s\frac{\dd s'}{(p-s')^2},\nonumber\\
\qquad &= \frac{\rho_{1,2}}{2s} \left[\frac{1}{p-s}-\frac{1}{p}\right],\nonumber\\
\qquad &= \frac{\rho_{1,2}}{2p(p-s)},
\end{align}

which is a rational function of $s$, as expected. In particular $h(1)=\rho_{1,2}/(2p\varepsilon)$, so that $F_{\star} = 2\pi h(1) = \pi \rho_{1,2}/(p\varepsilon)$. One may now evaluate the ellipse-arc contribution for the single double-pole law as

\begin{align}
\int h\,W\,\dd\phi &= \frac{ \rho_{1,2} }{ 2p } \int \frac{W\,\dd\phi}{p-s}.
\label{eqn:integralhwphi}
\end{align}

Both ingredients of this integral are already available in the variable $t=\tan(\phi/2)$. From Equation~(\ref{eqn:sidentity}), one may write the $(p-s)$ term in the denominator as

\begin{align}
p - s &= p - \Big( \frac{P(t)}{(1+t^2)^2}  + 1 \Big),\nonumber\\
\qquad &= \varepsilon-\frac{P(t)}{(1+t^2)^2},\nonumber\\
\qquad &= \frac{\varepsilon(1+t^2)^2-P(t)}{(1+t^2)^2},
\end{align}

where we have used the relation $p=1+\varepsilon$. Using $W\,\dd\phi = 2Q(t)\,\dd t/(1+t^2)^2$ from before, one may now write the integral from Equation~(\ref{eqn:integralhwphi}) as

\begin{align}
\int h\,W\,\dd\phi &= \frac{ \rho_{1,2} }{ 2p } \int \frac{2Q(t)\,\dd t/\cancel{(1+t^2)^2}}{\frac{\varepsilon(1+t^2)^2-P(t)}{\cancel{(1+t^2)^2}}},\nonumber\\
\qquad&= \frac{ \rho_{1,2} }{ 2p } \int \frac{2Q(t)}{T(t)}\,\dd t,
\end{align}

where we define $T(t) \equiv \varepsilon (1+t^2)^2 - P(t)$, a quartic in $t$ with real coefficients. Thus, the integrand is now a ratio of two polynomials in $t$, a quadratic over a quartic. For generic parameters the four roots $t_r$ of $T$ are distinct, and so using the Heaviside cover-up method\footnote{
$X(t)/Y(t) = \sum_r \dfrac{X(t_r)}{\dd Y/\dd t\,|_{t_r}}\,(t-t_r)^{-1}$ where $\deg X<\deg Y$, the roots $t_r$ are all distinct and the sum runs over all roots of $Y(t)$.
}, one may decompose $2Q/T$ into partial fractions as

\begin{align}
\frac{2Q(t)}{T(t)} &= \sum_{r=1}^{4} \frac{\Lambda_r}{t-t_r},
\label{eqn:2QoverT}
\end{align}

where the residue, $\Lambda_r$, is given by

\begin{align}
\Lambda_r &\equiv \frac{2Q(t_r)}{ \frac{\dd T}{\dd t}\big|_{t_r} },
\end{align}

and therefore

\begin{align}
\int h\,W\,\dd\phi &= \frac{ \rho_{1,2} }{ 2p } \int_{t_1}^{t_2} \frac{2Q(t)}{T(t)}\,\dd t,\nonumber\\
\qquad &= \frac{ \rho_{1,2} }{ 2p } \sum_{r=1}^{4} \Lambda_r \Big[\log(t-t_r)\Big]_{t_1}^{t_2},
\label{eqn:hWsolved}
\end{align}

where $t_i = \tan(\phi_i/2)$ for the arc end-points $\phi_i$. Equation~(\ref{eqn:hWsolved}) is only useful if it is real and finite when applied to our arcs integrals, but this can be shown to indeed be the case using three arguments. First, the integrand will never explode to infinities with $t=t_r$, because by construction the poles live outside the stellar disk. Remember that roots are defined as satisfying $T(t_r)=0$, where we have $T(t)=(p-s)(1+t^2)^2$. For a real root then, $T(t_r)=0$ must correspond to $s=p$ i.e. the planet's edge intersects the circle (centered at the origin) of radius $r=\sqrt{p}=\sqrt{1+\varepsilon}$, which always lives outside of the stellar disk. The arcs that we integrate live in the stellar disk though, and thus they never reach that circle, and hence no real root $t_r$ lies on our arcs.

\begin{figure}
\begin{center}
\includegraphics[width=\columnwidth,angle=0,clip=true]{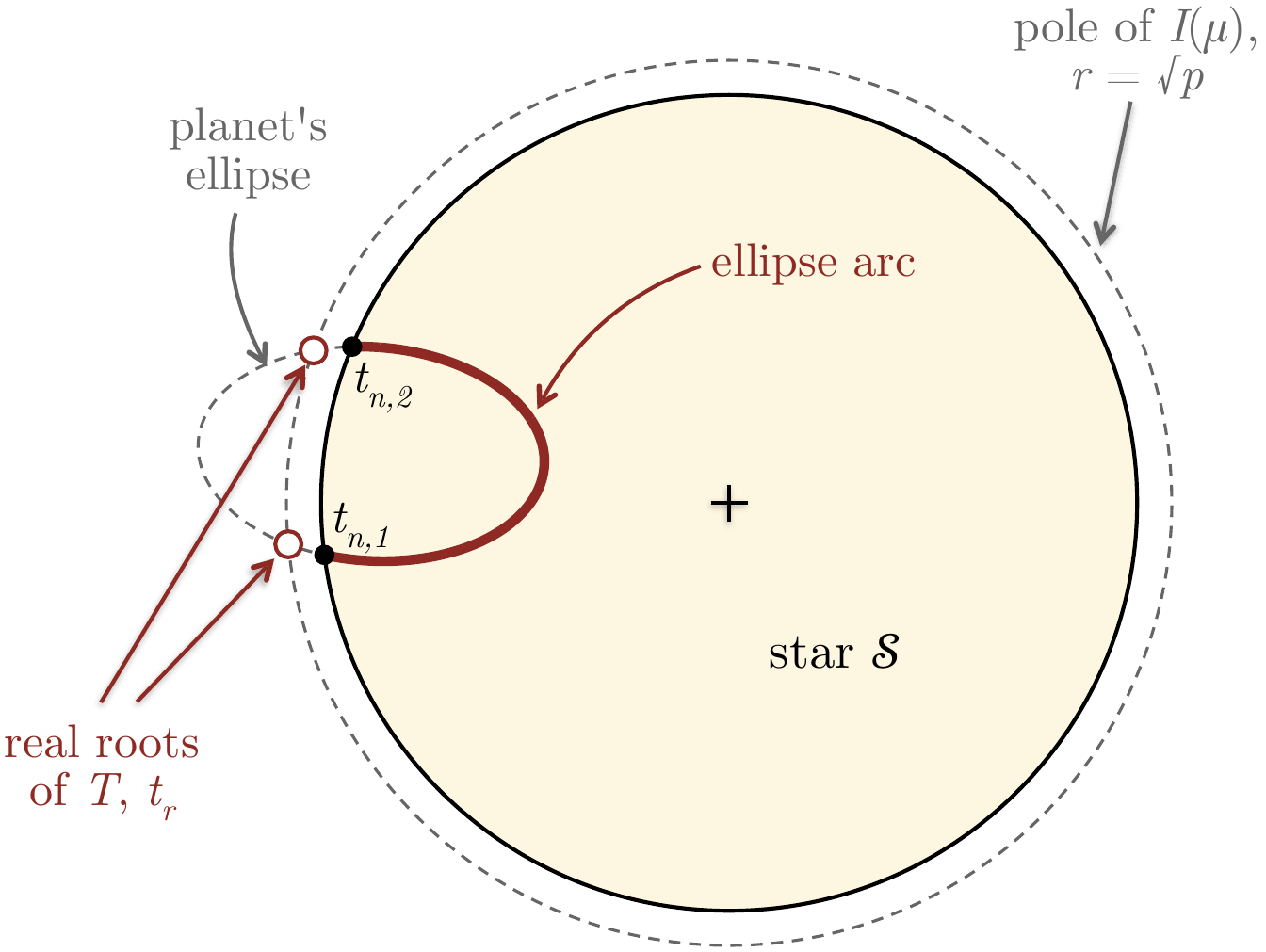}
\caption{
Location of the real roots of $T(t)$ for the limb-darkening law $I(\mu)\propto1/(\mu^2+\varepsilon)^2$, where $p=1+\varepsilon$. The limb-darkening law diverges on the circle $r=\sqrt{p}$ (dashed line), just outside the stellar disk. The planet's edge crosses this circle at two points (open circles), which are the real roots of $T$. The ellipse arc we integrate (red) runs between the limb crossings
$t_{n,1}$ and $t_{n,2}$ and lies inside the star, so it never meets a root of $T$, thereby avoiding divergences.
}
\label{fig:roots}
\end{center}
\end{figure}

Second, consider the case where $t_r$ is complex, in which case $\log(t-t_r)$ in Equation~(\ref{eqn:hWsolved}) becomes the logarithm of a complex number and requires exposition. Writing $t_r=u_r+\ii v_r$, one may verify by differentiation (also see \citealt{gradshteyn:2007}) that

\begin{align}
\int\frac{\dd t}{t-t_r} &= \tfrac{1}{2} \log\big[ (t-u_r)^2+v_r^2 \big]+\ii\arctan\Big( \frac{t-u_r}{v_r} \Big),
\label{eqn:complexlog}
\end{align}

and this is the meaning of $\log(t-t_r)$ in Equation~(\ref{eqn:hWsolved}). Both components are ordinary real functions of $t$, continuous for all real $t$ since $v_r\neq0$. For a real root ($v_r=0$) the expression reduces to $\log|t-t_r|$, which is likewise continuous along the arc because, by the first point, $t_r$ does not lie on it.

Third, an arc that passes through $\phi=\pi$ is integrated in two pieces, from $t_1$ to $+\infty$ and from $-\infty$ to $t_2$, so Equation~(\ref{eqn:hWsolved}) must be evaluated at $t=\pm\infty$. Of course, each term $\Lambda_r\log(t-t_r)$ will diverge there. However, as $t$ becomes ever larger ($|t|\gg|t_r|$), every $\log(t-t_r)$ diverges in the same way as $\log|t|$. In other words, one may write that

\begin{align}
\sum_{r=1}^{4}\Lambda_r\log(t-t_r) &= \sum_{r=1}^{4}\Lambda_r\log|t| + \text{(finite terms)},\nonumber\\
\qquad&= \log|t|\sum_{r=1}^{4}\Lambda_r + \text{(finite terms)},
\end{align}

where the finite terms remain bounded as $|t|\to\infty$. The only divergent piece is therefore proportional to $\sum_r\Lambda_r$, and fortunately this sum also vanishes, as we prove here. Recall our partial-fraction identity from Equation~(\ref{eqn:2QoverT}), which
holds for all $t$:
                                                      
\begin{align}
\frac{2Q(t)}{T(t)}=\sum_{r=1}^{4}\frac{\Lambda_r}{t-t_r}.
\end{align}

Now, perform a series expansion of each term on the right for $|t|\gg|t_r|$, giving

\begin{align} \frac{1}{t-t_r}=\frac{1}{t}\cdot\frac{1}{1-t_r/t}=\frac{1}{t}+\frac{t_r}{t^2}+\frac{t_r^2}{t^3}+\dots
\end{align}

And thus, in the large $|t|$ limit, Equation~(\ref{eqn:2QoverT}) becomes

\begin{align}
\frac{2Q(t)}{T(t)} &= \frac{\sum_r\Lambda_r}{t}+\frac{\sum_r\Lambda_rt_r}{t^2}+\dots
\label{eqn:QoverTexpansion}
\end{align}

Since $2Q$ is a quadratic and $T$ is a quartic, then at large $|t|$ the leading behaviour is $2Q/T\propto t^2/t^4=t^{-2}$. Crucially, there is no $t^{-1}$ term on the left-hand side of Equation~(\ref{eqn:QoverTexpansion}). Since the two sides are equal for every $t$, then their $t^{-1}$ coefficients must agree, and thus $\sum_r\Lambda_r=0$. With the divergent piece removed, the limit of the sum is the limit of the finite terms. From Equation~(\ref{eqn:complexlog}), these are

\begin{align} \sum_{r=1}^{4}\Lambda_r\Big\{\tfrac12\log\Big[\big(1-\tfrac{u_r}{t}\big)^2+\big(\tfrac{v_r}{t}\big)^2\Big]+\ii\arctan\Big(\frac{t-u_r}{v_r}\Big)\Big\},
\end{align}

where the arctangent is absent for real roots. As $|t|\to\infty$ the logarithm tends to zero and the arctangent to $\pm\tfrac{\pi}{2}\,\mathrm{sgn}(v_r)$, giving

\begin{align} \lim_{t\to\pm\infty} \sum_{r=1}^{4} \Lambda_r\log(t-t_r) &= \pm \frac{\ii\pi}{2} \sum_{v_r\neq0} \Lambda_r\,\mathrm{sgn}(v_r),
\label{eqn:sumlimit}
\end{align}

where the sum runs over the complex roots only.

We can now assemble $\Delta F$ for the double-pole law. As in Section~\ref{sub:evenLD}, we start from Equation~(\ref{eqn:master2}), which splits $\Delta F$ into limb arcs and ellipse arcs. These take the same form as before, except now we have

\begin{align}
\alpha &= h(1)\sum_m\big(\theta_{m,2}-\theta_{m,1}\big),\nonumber\\
\qquad &= \frac{\rho_{1,2}}{2p\varepsilon} \sum_m\big(\theta_{m,2}-\theta_{m,1}\big),
\end{align}

and $\theta_{m,i}$ come from the same arc end-points as before (see Section~\ref{sub:arcends}), independent of our choice of limb darkening law. The ellipse arcs follow from Equation~(\ref{eqn:hWsolved}) with $t_{n,i}=\tan(\phi_{n,i}/2)$, such that

\begin{align}
\Delta F &= \alpha + \frac{\rho_{1,2}}{2p} \sum_n \sum_{r=1}^{4} \Lambda_r \Big[ \log(t-t_r) \Big]_{t_{n,1}}^{t_{n,2}}.
\label{eqn:DeltaFpole}
\end{align}

Because $T$ is built only from the ellipse (via $P$) and $\varepsilon$, its roots $t_r$ and corresponding residues $\Lambda_r$ do not actually depend on the arc. Accordingly, they may be computed once and shared by all ellipse arcs. In the case of real roots, this is evident from Figure~\ref{fig:roots}; they are simply where the planet's edge meets the circle $r=\sqrt{p}$. We also add that any arc containing $\phi=\pi$ (or $3\pi$, for an arc that wraps past $2\pi$) will be split there, and its end-point at $t=\pm\infty$ may be evaluated using Equation~(\ref{eqn:sumlimit}).

Thus far, we have assumed that the planet's edge crosses the stellar limb, thereby defining the arcs we need to integrate over. But if, instead, the quartic of Equation~(\ref{eqn:quartic}) has no real roots, then there are no crossings, and the three scenarios identified in Section~\ref{sub:arcends} carry over unchanged. Two of these are trivial: the star lying inside the planet still gives $F=0$, and no overlap still gives $\Delta F=0$. However, the planet lying entirely inside the star deserves re-assessing, because its single ellipse arc over $[0,2\pi]$ necessarily passes through $\phi=\pi$, and so it is split as described earlier. Integrating from $t=0$ to $+\infty$ and from $-\infty$ to $0$, the $t=0$ terms cancel, and with $\alpha=0$, Equation~(\ref{eqn:sumlimit}) gives



\begin{align}
\Delta F &= \frac{ \pi\rho_{1,2} }{2p} \sum_{v_r\neq0} \ii\Lambda_r\,\mathrm{sgn}(v_r).
\end{align}

Writing each residue as $\Lambda_r=x_r+\ii y_r$, the summand becomes $\ii\Lambda_r = \ii x_r - y_r$, such that

\begin{align}
\Delta F &= \frac{ \pi\rho_{1,2} }{2p} \Big[ -\sum_{v_r\neq0} y_r\,\mathrm{sgn}(v_r) + \ii\sum_{v_r\neq0} x_r\,\mathrm{sgn}(v_r) \Big].
\end{align}

This must be real because the original integrand, $2Q(t)/T(t)$, is a ratio of polynomials with real coefficients, evaluated at real $t$, and is finite along the arc (as established earlier). Its integral is therefore a real number. Since the expression above is an exact rewriting of that integral, its imaginary part must vanish, leaving

\begin{align}
\Delta F &= -\frac{ \pi\rho_{1,2} }{2p} \sum_{v_r\neq0} y_r\,\mathrm{sgn}(v_r).
\end{align}

\subsection{Generalization to Multiple Poles}
\label{sub:genhybrid}

Thus far, we have shown that a single double-pole law yields a transit light curve composed entirely of elementary functions: logarithms and arctangents of the roots of a quartic ($T(t)$), evaluated with the same arc end-points used for the even-power law (see Section~\ref{sub:arcends}). However, recall that our general hybrid law (Equation~\ref{eqn:hybridgen}) consists of both even-power terms and an arbitrary number of pole terms, each of order $l\ge2$ and with its own position $\varepsilon_{\kappa}$. We now turn to this more general case.

As we will shortly show, if we limit ourselves to double poles only ($l=2$), no new integrals are needed, since the general law can be assembled wholly from results we have already established. As we show in a companion paper \citep{ldhybrid:2027}, a law built using even-powers and double-poles alone is already sufficient to reach sub-ppm accuracy against modern stellar atmosphere models, and thus in what follows we limit ourselves to such. However, as already discussed earlier, by constructing $h(s)$ as a rational function, it will indeed manifest elementary light curves for higher order poles too ($l\geq3$).

To generalize, the key observation is that $h$ is linear in $I$ (Equation~\ref{eqn:h}). For example, if $I(s') = \sum_q \mathbb{I}_q(s')$, then $h(s) = \nicefrac{1}{2s} \int I(s')\,\dd s' = \nicefrac{1}{2s} \int \sum_q \mathbb{I}_q(s')\,\dd s' = \nicefrac{1}{2s} \sum_q \int \mathbb{I}_q(s')\,\dd s'$, where each $h_q$ follows from its own $\mathbb{I}_q$. Since $\Delta F$ and $F_\star$ depend on $I$ only through $h$, then each term of the law may be treated separately and the results summed. The even-power terms contribute exactly as in Section~\ref{sub:evenLD}, while each double pole $\kappa$ contributes a term of the form of Equation~(\ref{eqn:DeltaFpole}), with its own $\varepsilon_\kappa$, $p_\kappa=1+\varepsilon_\kappa$, quartic $T_\kappa$, roots $t_{\kappa,r}$ and residues $\Lambda_{\kappa,r}$. The arc end-points, and hence $\theta_{m,i}$ and $t_{n,i}$, depend only on the geometry and so are shared by all terms. Putting the pieces together, we have

\begin{align}
\Delta F =& \alpha + \sum_n \sum_{j} \Psi_{n,j} \nonumber\\
\qquad& + \sum_\kappa \frac{\rho_{\kappa,2}}{2p_\kappa} \sum_n \sum_{r=1}^{4} \Lambda_{\kappa,r} \Big[ \log(t-t_{\kappa,r}) \Big]_{t_{n,1}}^{t_{n,2}},
\label{eqn:DeltaFhybrid}
\end{align}

where $\Psi_{n,j}$ are the even-power arc integrals of Section~\ref{sub:evenLD}, and the $h(1)$  term in $\alpha=h(1)\sum_m(\theta_{m,2}-\theta_{m,1})$ may be expressed as

\begin{align}
h(1) &= \sum_{i=0}^{N} \frac{ c_{2i} }{ 2(i+1) } + \sum_{\kappa} \frac{\rho_{\kappa,2}}{2p_\kappa\varepsilon_\kappa},
\end{align}

with $F_\star=2\pi h(1)$ as before.

                                                                  


\section{Discussion}
\label{sec:discussion}

We have shown how the transit of an oblate (or spherical) planet in front of a limb darkened star may be expressed in terms of purely elementary functions. Our limb darkening law is a hybrid of two: the even-powers of a polynomial law, and a new double-pole plus higher order poles law. Together, we refer to this as the hybrid law, given in Equation~(\ref{eqn:hybridgen}).

\subsection{Capturing the limb}
\label{sub:dIdr}

Crucially, we have not yet demonstrated that our hybrid law is actually sufficiently flexible to capture realistic intensity profiles generated using stellar atmosphere models. Recall that for an even-powered law, we discussed earlier (see Section~\ref{sub:oddLD}) that such an intensity profile is unable to capture the steep drop-off behaviour typically seen in simulations \citep{claret:2000,sing:2010}. We have yet to demonstrate this point, nor indeed address whether our proposed hybrid law remedies it, and thus we turn to that now. Consider limiting ourselves to just the double-poles ($l=2$), and re-writing the hybrid law of Equation~(\ref{eqn:hybridgen}) as $I(r)$ rather than $I(\mu)$, giving

\begin{align}
I(r) &= \sum_{i=0}^{N} c_{2i}\,(1-r^2)^i + \sum_{\kappa} \frac{\rho_{\kappa}}{(1-r^2+\varepsilon_{\kappa})^2}.
\label{eqn:Idoublepole}
\end{align}

The gradient of this intensity profile is thus given by

\begin{align}
\frac{\dd I}{\dd r} &= -2r \left[ \sum_{i=1}^{N} i\,c_{2i}\,(1-r^2)^{i-1} - \sum_{\kappa}
\frac{2\,\rho_{\kappa}}{(1-r^2+\varepsilon_{\kappa})^{3}} \right],
\label{eqn:dIdr}
\end{align}

which may be evaluated at the limb to yield

\begin{align}
\frac{\dd I}{\dd r}\bigg|_{r=1} &= -2c_2 + 4 \sum_{\kappa}\frac{A_{\kappa}}{\varepsilon_{\kappa}},
\label{eqn:dIdrlimb}
\end{align}

where we have defined $A_k \equiv \rho_{\kappa}/\varepsilon_{\kappa}^{2}$, a term that describes the intensity of each pole term at the limb. We can thus see that the even-powered law's gradient equals $-2 c_2$ at the limb i.e. governed by a single term. No matter how sharp the gradient should be (according to atmosphere models), the even-powered law therefore has very limited leverage to absorb that, since $c_2$ is also required to fit the rest of the profile too.

\begin{figure*}
\begin{center}
\includegraphics[width=17.4cm,angle=0,clip=true]{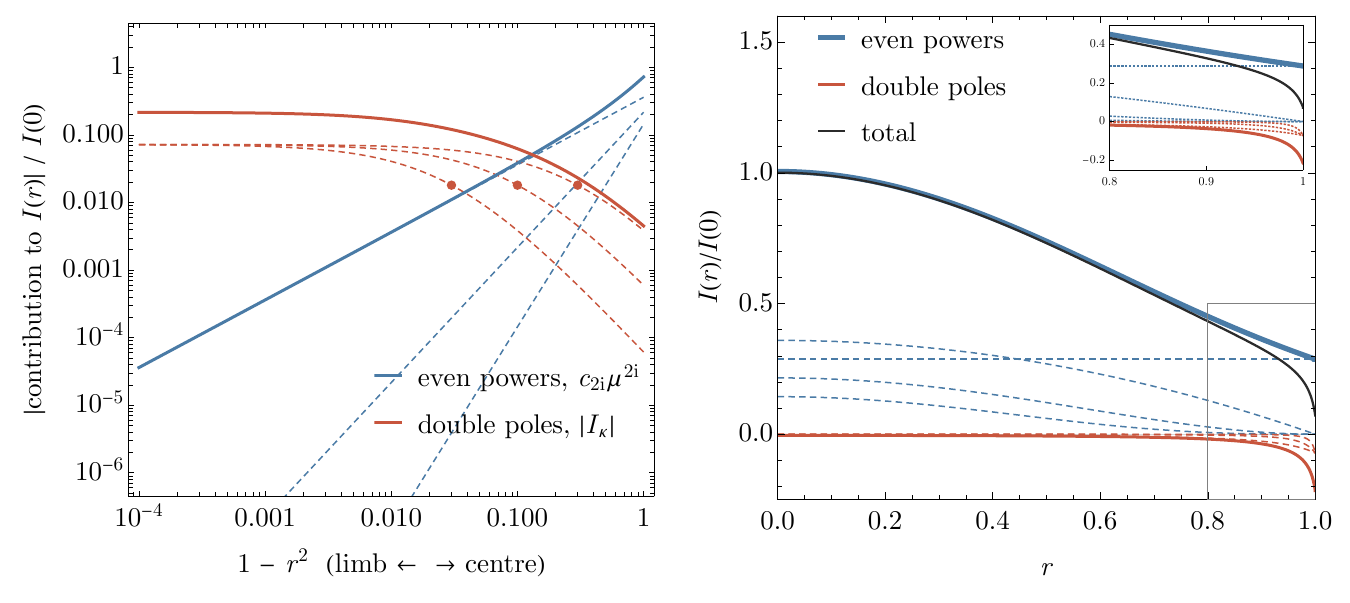}
\caption{
Illustration of how the even-power (blue) and double-pole (red) components of our hybrid limb darkening law (Equation~\ref{eqn:hybridgen}) sculpt the intensity profile. For the even-power, we include the $\mu^0$, $\mu^2$, $\mu^4$ and $\mu^6$ components (shown individually in dashed blue), and for the double-poles include three terms, $\varepsilon_\kappa=0.03,0.1,0.3$ (shown individually in dashed red). This example adopts $c_0,c_2,c_4,c_6=0.4,0.5,0.3,0.2$ and three double poles with common limb amplitude $A_\kappa\equiv\rho_\kappa/\varepsilon_\kappa^2=-0.1$.
\textit{Left:} magnitude of each contribution versus $1-r^2$, running from the limb (left) to disk centre (right). Each even-power term $c_{2i}\mu^{2i}$ vanishes at the limb and grows towards disk centre, whereas each double-pole term shows qualitatively opposite behavior. Dots mark $1-r^2=\varepsilon_\kappa$, where $|I_\kappa|=|A_\kappa|/4$, separating the two regimes.
\textit{Right:} the same terms with their signs, plus the constant $c_0$, versus $r$, with the total intensity shown in black; the inset zooms on $0.8\leq r\leq1$. The total follows the even-power sum across the interior, and then the double poles produce a steep decline confined to the limb.
}
\label{fig:LDprofiles}
\end{center}
\end{figure*}

In contrast, the double-poles have enormous freedom since we are free to set the pole positions, $\varepsilon_{\kappa}$ wherever we so choose. Indeed, for a given limb amplitude $A_{\kappa}<0$, pushing $\varepsilon_{\kappa}$ towards zero (i.e.\ moving the pole closer to the stellar limb) makes the gradient arbitrarily steep via Equation~(\ref{eqn:dIdrlimb}).

One might worry that the double poles suffer the same limitation as $c_2$ earlier, i.e. their flexibility to capture the limb is restricted since they too must be consistent with the rest of the profile. However, for a given choice of $A_{\kappa}$, each pole term is largely confined to a layer of thickness $\sim\varepsilon_{\kappa}$ near the limb, and its contribution to the total stellar flux vanishes as $\varepsilon_{\kappa}\to0$. This is visually evident\footnote{
It can also be shown mathematically. Let us denote the contribution of the $\kappa$-th double pole to the intensity as $I_{\kappa}(r) \equiv \rho_{\kappa}/(1-r^2+\varepsilon_{\kappa})^2 = A_{\kappa}/[1+(1-r^2)/\varepsilon_{\kappa}]^2$. Each magnitude $|I_{\kappa}(r)|$ is largest at the limb, where $I_{\kappa}=A_{\kappa}$, and decreases monotonically inwards. $|I_{\kappa}(r)|$ then reaches $|A_{\kappa}|/4$ at $1-r^2=\varepsilon_{\kappa}$ and $\simeq |A_{\kappa}|\varepsilon_{\kappa}^2/(1-r^2)^2$ for $1-r^2\gg\varepsilon_{\kappa}$, so $I_{\kappa}(r)$ is confined to a layer of thickness $\sim\varepsilon_{\kappa}$ in $r$ at the limb. Its contribution to the total stellar flux, $\int_0^1 2\pi r\,I_{\kappa}(r)\,\dd r = \pi A_{\kappa}\varepsilon_{\kappa}/(1+\varepsilon_{\kappa})$, likewise vanishes as $\varepsilon_{\kappa}\to0$.
} by inspection of Figure~\ref{fig:LDprofiles}. The limb gradient can therefore be steepened without disturbing the interior, a freedom unavailable to $c_2$. This reveals how, within the broader context of the hybrid law, the role of the pole terms is to sharpen the limb drop-off, but they contribute very little elsewhere. In that sense, they can be thought of as a limb-correction contribution to the even-power law.

\subsection{Physicality of the Hybrid Law}
\label{sub:physicality}

One might next question whether the hybrid law preserves the core facets of a physically-sound limb darkening, monotonicity and positive-everywhere intensity. With respect to monotonicity, inspection of Equation~(\ref{eqn:dIdr}) reveals the gradient is negative over the interval $0<r\le1$, provided that $c_{2i}\ge0$ for all $i\ge1$ and $\rho_{\kappa}\le0$ for all $\kappa\ge1$. This generalizes to a hybrid law including triple-poles or higher, with the condition simply becoming $\rho_{\kappa,l}\le0$.

Under these conditions the hybrid law is thus monotonic and since $\dd I/\dd r<0$ then the minimum intensity occurs at the limb, $r=1$. From Equation~(\ref{eqn:hybridgen}), $I(r=1)$ may be expressed as

\begin{align}
I(r=1) &= c_0 + \sum_{\kappa} \sum_{l\ge2} \frac{\rho_{\kappa,l}}{\varepsilon_{\kappa}^l},
\end{align}

and thus the condition $I(1)>0$ is satisfied by

\begin{align}
c_0 \geq - \sum_{\kappa} \sum_{l\ge2} \frac{\rho_{\kappa,l}}{\varepsilon_{\kappa}^l}.
\end{align}

\subsection{Applications}
\label{sub:applications}

The hybrid limb darkening law of Equation~(\ref{eqn:hybridgen}) can include an arbitrarily large number of limb darkening coefficients. The more terms that are included, the more flexibility the law will have, and thus the closer it can match simulations of realistic intensity profiles. However, if the limb darkening coefficients are being freely varied in a transit fit, then low-dimensional, compact limb darkening laws are preferred. In our companion paper \citep{ldhybrid:2027}, we propose three such realizations of a compact hybrid law, which we dub hybrid2, hybrid4 and hybrid5. The 2-parameter hybrid2 law is given by

\begin{align}
I(\mu) = u_0 + u_1\,\mu^2 + \frac{u_2}{(\mu^2+\varepsilon)^2}
\label{eqn:hybrid2}
\end{align}

where normalization sets $u_0 = 1 - u_1 - u_2/(1+\varepsilon)^2$ and the pole may be fixed to $\varepsilon=0.36$, as \citet{ldhybrid:2027} reports this provides good agreement to realistic intensity profiles for commonly used optical to infrared bandpasses. Indeed, hybrid2 was found to reproduce transit light curves ($R_P/R_{\star} = 0.1$) to a median accuracy of 42–43 ppm (across all tested bands and atmosphere models), about the same as the quadratic law (41–51 ppm), but with smaller worst-case errors (99th percentile 82–112 against 98–133 ppm; maximum 109–344 against 131–507 ppm). Thus, the hybrid2 can serve as the flux routine for quadratic-law use cases. Indeed, the \citet{q1q2:2013} re-parameterization trick can be used for hybrid2, such that users can sample in $(q_1,q_2)$ over the interval $[0,1]$ to guarantee physically sound limb darkening coefficients:

\begin{align}
q_1 &= \Big( u_1 - \frac{ (1 + 2\varepsilon) u_2
}{
\varepsilon^2 (1 + \varepsilon)^2 } \Big)^2,\\
q_2 &= \frac{ \varepsilon^2 (2 + 3\varepsilon) \big( (1+\varepsilon)^3 u_1 - 2u_2 \big)
}{
2(1 + 3\varepsilon + 3\varepsilon^2) \big( \varepsilon^2 (1 + \varepsilon)^2 u_1 - (1 + 2\varepsilon) u_2 \big)}.
\end{align}

And the inverse relations are:

\begin{align}
u_1 &= \frac{ 2\sqrt{q_1} }{ 2  + 9\varepsilon + 9\varepsilon^2 }\Big( (1 + 2\varepsilon )( 1 + 3\varepsilon + 3\varepsilon^2 ) q_2 - \varepsilon^2( 2 + 3\varepsilon )\Big),\\
u_2 &= -\frac{ \sqrt{q_1} \varepsilon^2 (1+\varepsilon)^2 }{2 + 9\varepsilon + 9\varepsilon^2 }\Big( (1 + \varepsilon)(2 + 3\varepsilon) - 2(1 + 3\varepsilon + 3\varepsilon^2) q_2\Big).
\end{align}

For users needing more precise limb darkening treatments, the hybrid4 and hybrid5 laws are accurate at a level superior to any current observational capabilities, hybrid4 given by

\begin{align}
I(\mu) = u_0 + u_1\,\mu^2 + u_2\,\mu^4 + \sum_{k=0}^{1} \frac{u_{k+3}}{(\mu^2+\varepsilon_k)^2},
\label{eqn:hybrid4}
\end{align}

where poles are related by $\varepsilon_k = e^{(8\pi/5)\left(\sqrt{k+1/2}-\sqrt{2}\right)}$, such that $\varepsilon_k=0.0286,\ 0.3858$. Against realistic intensity profiles from multiple models and bandpasses, hybrid4 reproduces transit light curves ($R_P/R_{\star} = 0.1$) to a median accuracy of 1.5–2.1 ppm, on a par with Claret's four-term law which yielded 1.1–3.4 ppm (see \citealt{ldhybrid:2027}). The hybrid5 law is even more accurate and we direct the reader to \citet{ldhybrid:2027} for more details on this and the previous two laws.


\subsection{Validation}
\label{sub:validation}

We have coded up an implementation of the transit formulae with the hybrid laws (\limbdarkfast) in \texttt{C++}, \texttt{Python}, \texttt{IDL}, \texttt{Julia} and \texttt{Fortran}, available at \limbdarkfastWWW. These can serve as the flux routine within popular code packages like \batman\ \citep{batman:2015}, \juliet\ \citep{juliet:2019} and \exofast\ \citep{exofast:2013}. We note that since the transit model is elementary, analytic derivatives may be evaluated, which is helpful for some inference approaches.

Following \citet{agol:2020}, \limbdarkfast\ was validated in two ways. First, every version reproduces a set of reference fluxes (3016 spherical and 5541 oblate configurations per law) computed by direct numerical integration of the intensity over the occulted region in 40-digit arithmetic. These span planet-to-star radius ratios from 0.01 to 2, flattenings up to 0.7, each contact point approached to within $10^{-14}$, and outlines tangent to the stellar limb or to a pole circle. All versions agree with the reference fluxes to better than $5\times10^{-15}$.

\begin{figure}
\begin{center}
\includegraphics[width=\columnwidth]{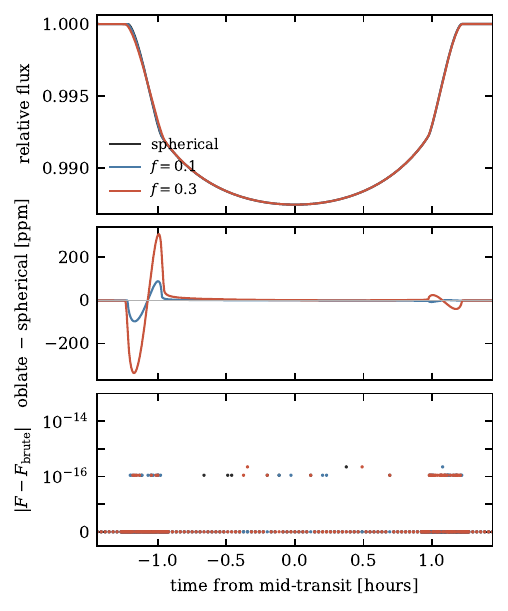}
\caption{
Transits across a star with hybrid4 limb darkening (Equation~\ref{eqn:hybrid4} with $u_1=0.6746$, $u_2=-0.1913$, $u_3=-8.356\times10^{-5}$ and $u_4=-1.043\times10^{-2}$, and $u_0$ set by $I(1)=1$)
of a planet with area-equivalent radius $R_P/R_\star=0.1$, $b=0.3$, $a/R_\star=10$ and $P=3$\,d. The planet has projected flattening $f=0$, $0.1$ or $0.3$, with a projected obliquity of $30^\circ$. Top: light curves. Middle: oblate minus spherical (equal-area) planet. Bottom: absolute difference between the closed-form flux and an independent brute-force integration; points at ``0'' agree exactly in double precision.
}
\label{fig:validation}
\end{center}
\end{figure}

Second, we compared \limbdarkfast\ against an independent brute-force integration, which sums $I(r)\,r\,\Delta\theta(r)$ over stellar annuli, where $\Delta\theta(r)$ is the angle each annulus spends inside the planet's outline. Along the light curves of Figure~\ref{fig:validation} the two agree to $\leq2\times10^{-16}$, including through ingress and egress. Finally, with its pole limb darkening coefficient set to zero, hybrid2 reduces to $I=1-w(1-\mu^2)$, which is also a quadratic law with $(u_1,u_2)=(2w,-w)$. For this profile, \limbdarkfast\ agrees with \batman\ \citep{batman:2015} for a spherical planet to $5\times10^{-14}$, and with \squishy\  \citep{squishy:2024} for an oblate planet ($f=0.1$) to $1\times10^{-15}$.

Table~\ref{tab:timing} lists the cost per flux evaluation. For a spherical planet, hybrid2 costs about half as much as the quadratic law in \batman, and hybrid4, whose accuracy is comparable to the four-term law of \citet{claret:2000}, is about 30 times faster than \batman's four-term law at its default 1\,ppm tolerance. For an oblate planet the cost is dominated by solving the quartics, and the elementary forms are between one and three times faster than numerical quadrature of the quadratic law in \squishy.

\begin{deluxetable}{llll}
\tablecaption{Cost per flux evaluation (single thread, double precision, Intel Xeon W-2191B). \label{tab:timing}}
\tablehead{\colhead{Code} & \colhead{Law} & \colhead{Planet} & \colhead{Cost}}
\startdata
\limbdarkfast\ (C++) & hybrid2, 4, 5 & spherical & 37, 47, 59\,ns \\
\batman & quadratic & spherical & 75\,ns \\
\batman & four-term (1, 0.01\,ppm) & spherical & 1.6, 14\,$\mu$s \\
\limbdarkfast\ (C++) & hybrid2, 4, 5 & oblate ($f=0.1$) & 5.3, 9.7, 13.5\,$\mu$s \\
\squishy & quadratic & oblate ($f=0.1$) & 15\,$\mu$s \\
\enddata
\tablecomments{Points span a transit chord with $R_P/R_\star=0.1$ and $b=0.3$; oblate cases use
$\theta=30^\circ$. \batman\ and \limbdarkfast\ times exclude the orbit calculation; the \squishy\ time (JAX, after compilation) includes it.}
\end{deluxetable}



\begin{acknowledgments}

The author acknowledges support from NASA via awards \#80NSSC23K1313 and JWST-GO-06491.004.
The author also acknowledges the generous support of Benjamin Zigrang, Brian Cartmell, Mike Hedlund, The Queen Road Foundation Inc, Tom Donkin, Aaron Davenport, Axel Nimmerjahn, Chad Souter, Craig Frederick, Douglas Daughaday, Emerson Garland, Jason Rockett, Josh Alley, Leigh Deacon, Marcus Gillette, Marisol Adler, Mark Elliott, Mathew Farabee, Mike Browne, Oscar Buitrago, Philip Johnston, Ryan Provost, Steve Larter, Tristan Zajonc, Warren Smith, Andrew Schoen, Benjamin Kingston, Jason Bryant, Liam MacFarlane, Michael Simmons, Nicholas De Haan, Paul Borisoff, Richard Williams, Stephen Lee, Steven Patterson \& Zachary Danielson.

\end{acknowledgments}


\software{\limbdarkfast\ (this work),
          \batman\ \citep{batman:2015},
          \squishy\ \citep{squishy:2024},
          JAX \citep{jax:2018},
          NumPy \citep{numpy:2020},
          SciPy \citep{scipy:2020},
          mpmath \citep{mpmath:2023},
          Matplotlib \citep{matplotlib:2007}.}

{\large\it AI Disclosure:} This paper was written by a human. AI tools were used to check algebraic derivations, to verify the author's statements about the prior literature, to suggest improvements to the language of the manuscript and plots, and to write the benchmarking and independent brute-force validation scripts. The GAI tool used was Claude Opus 5.5 (Anthropic). All derivations, citations and text were checked by the author, and responsibility for the final manuscript lies entirely with the author.

\bibliography{manuscript}{}
\bibliographystyle{aasjournalv7_surnames_only}



\end{document}